\documentclass[aps,prd,preprintnumbers,nofootinbib,12pt]{revtex4-1}
\usepackage{graphicx}
\usepackage{booktabs}
\usepackage{float}
\usepackage{xcolor}
\usepackage{amsmath}
\usepackage{hyperref}

\begin{document}
\raggedbottom
\setlength{\abovedisplayskip}{7pt}
\setlength{\belowdisplayskip}{7pt}
%
%
\title{Detector-level feasibility study of resonant NMSSM \\ di-Higgs production in the $b\bar b\gamma\gamma$ channel}
\author{Bilgehan Bar\i\c{s} \"Oner}
\email{obb1e26@soton.ac.uk}
\affiliation{School of Physics and Astronomy, University of Southampton, Highfield, Southampton SO17 1BJ, UK}
\author{Stefano Moretti}
\email{stefano@soton.ac.uk; stefano.moretti@physics.uu.se}
\affiliation{School of Physics and Astronomy, University of Southampton, Highfield, Southampton SO17 1BJ, UK}
\affiliation{Department of Physics and Astronomy, Uppsala University, Box 516, SE-751 20 Uppsala, Sweden}

\begin{abstract}
{\small
We investigate the prospects for observing resonant production of Standard Model (SM)-like Higgs boson pairs in the Next-to-Minimal Supersymmetric SM (NMSSM) at the High-Luminosity Large Hadron Collider (HL-LHC), focusing on the $b\bar b\gamma\gamma$ final state.
We perform a dedicated signal-to-background study incorporating, alongside the intrinsic background, both irreducible and reducible ones of SM origin, parton showering,
hadronisation and detector effects. We consider two representative NMSSM Benchmark Points (BPs) featuring a heavy CP-even Higgs boson with a mass of 700 or 800 GeV, resonantly 
decaying into a pair of SM-like Higgs bosons. Signal and background events are simulated using advanced Monte Carlo (MC) tools and analyses through dedicated kinematic selections.
A multivariate analysis based on Boosted Decision Trees (BDTs) is then employed to improve the discrimination between signal and background events. For an integrated luminosity of $4000~{\rm fb}^{-1}$, we obtain expected Asimov significances of 6.14 and 3.39 for the 700 and 800 GeV resonances, respectively. Our results demonstrate that the $b\bar b\gamma\gamma$ channel  can provide significant sensitivity to resonant di-Higgs
production in the NMSSM at the HL-LHC, thereby extending previous signal-level investigations towards a more realistic assessment of the experimental discovery potential.
}
\end{abstract}

\maketitle
\section{Introduction}
\label{sec:introduction}

Following the discovery of a Higgs boson at the LHC, understanding the structure of the scalar potential has become one of the central objectives of particle physics. In particular, the measurement of the Higgs boson trilinear self-coupling represents an essential step towards establishing the mechanism of Electro-Weak Symmetry Breaking (EWSB).
Higgs boson pair production provides direct sensitivity to this coupling and, simultaneously, constitutes an important probe of physics Beyond the SM (BSM)
\cite{Glover1988,Dicus1988,Kanemura2003,Dolan2013}.

Within the SM, the dominant mechanism for di-Higgs production at the LHC is gluon-gluon Fusion (ggF), which proceeds at Leading Order (LO) through heavy-quark loops. The destructive interference between the triangle and box contributions suppresses the corresponding cross section, making the process experimentally challenging. However, this suppression also renders Higgs pair production particularly sensitive to new physics effects. These may arise through modifications of the Higgs trilinear coupling, additional coloured particles circulating in the loops or new scalar $s$-channel resonances decaying into pairs of SM-like Higgs bosons \cite{Plehn1996,No2014,Batell2015,Huang2018}.

Among the possible extensions of the SM, supersymmetric theories offer a theoretically motivated framework in which the Higgs sector is necessarily enlarged \cite{Moretti2019}.
The NMSSM introduces an additional gauge-singlet superfield, leading to an extended spectrum of neutral and charged Higgs bosons \cite{Ellwanger2010}. In particular, the presence of additional CP-even neutral scalars opens the possibility of resonant di-Higgs production,
\begin{equation}
gg \to S_i^0 \to hh,
\end{equation}
where $h$ denotes the observed SM-like Higgs boson and $S_i^0$ ($i=1,2$) represents a heavier CP-even scalar. (Hereafter, we will limit ourselves to the case $i=1$.) Depending on the masses, widths and couplings of these additional states, resonant production may substantially enhance the di-Higgs rate and modify its invariant mass distribution.

The phenomenology of Higgs pair production in the NMSSM has been investigated in several studies \cite{Ellwanger2013,Cao2013,HuangNg2020}. In particular, the possible interplay between resonant and non-resonant contributions, including interference
effects involving additional coloured particles, can produce characteristic distortions of the di-Higgs invariant mass spectrum \cite{DawsonLewis2017,Feuerstake2025}.

In Ref.~\cite{Moretti2023}, a systematic decomposition of the contributions from squark loops to non-resonant di-Higgs production within the MSSM was developed. This approach was subsequently extended in Ref.~\cite{Moretti2025} to include resonant production through additional neutral Higgs bosons in the NMSSM. The latter study demonstrated that interference between resonant and non-resonant amplitudes, as well as between different BSM contributions, can significantly modify the expected signal distributions. Such effects can invalidate simplified descriptions based on isolated Breit--Wigner (BW) resonances and may provide valuable information about the underlying Higgs sector.

Ref.~\cite{Moretti2025} also investigated the phenomenology of several experimentally relevant Higgs pair decay channels, including $h\to b\bar b b\bar b$, $b\bar b\tau^+\tau^-$ and $b\bar b\gamma\gamma$, incorporating parton showering, hadronisation and aspects of event reconstruction. However, its primary objective was the detailed characterisation of the di-Higgs signal and its interference structure. A comprehensive signal-to-background analysis, accounting for not only the intrinsic\footnote{That is, the sum (squared) of all diagrams contributing to the $gg\to hh\to b\bar b\gamma\gamma$ process except the resonant ones $gg\to S^0_1\to hh\to b\bar b\gamma\gamma$. Hereafter, our signal is then defined as the squared of the latter plus the interference between the two.} but also the dominant reducible and irreducible backgrounds and optimising the separation between signal and background at detector level, was beyond its scope.

The present work addresses this limitation by extending the analysis of Ref.~\cite{Moretti2025} to a dedicated study of the $b\bar b\gamma\gamma$ final state.
Although its Branching Ratio (BR) is relatively small, this channel benefits from the excellent invariant mass resolution provided by the diphoton system, together
with the possibility of identifying the hadronically decaying Higgs boson through bottom-quark tagging. These features make it particularly attractive for searches for resonant di-Higgs production, as demonstrated by experimental investigations performed by the ATLAS
and CMS collaborations \cite{ATLAS2022,CMS-1,ATLAS2023}.

A realistic assessment of the sensitivity in this channel requires careful treatment of the backgrounds. Besides the irreducible continuum production of $b\bar b\gamma\gamma$, processes involving additional jets and photons can contribute when jets are misidentified
as photons or when light-flavour jets are mistagged as bottom-quark jets. The potentially large cross sections of these processes make their suppression essential for establishing the observability of a resonant signal.

To this end, we consider the dominant backgrounds from the SM and simulate their detector-level signatures alongside the NMSSM signal. Event generation, parton showering, hadronisation and detector simulation are performed using {\sc MadGraph}, {\sc Pythia} and {\sc Delphes}, respectively \cite{Madgraph, Pythia, Delphes2014}.

We focus on two representative NMSSM BPs featuring heavy CP-even Higgs bosons with masses of 700 and 800 GeV. The latter corresponds to a BP previously investigated in Ref.~\cite{Moretti2025}, thereby allowing a direct connection between the earlier signal-level phenomenology and the present signal-to-background analysis. The reconstruction of the two Higgs candidates is performed through dedicated kinematic selections, including invariant mass requirements and angular observables. To further improve the separation between signal and background, we employ a BDT  classifier based on the {\tt XGBoost} framework.

Our main objective is to determine whether the resonant structures identified in the earlier signal-level analysis can remain statistically significant once the relevant interference effects, all SM backgrounds, realistic detector effects and event-selection efficiencies are included simultaneously. We quantify the resulting sensitivity in terms of the expected statistical significance at the HL-LHC, considering an integrated luminosity of $4000~{\rm fb}^{-1}$. In this way, the present study provides a direct link between the theoretical predictions for resonant di-Higgs production in the NMSSM and their potential experimental observability.

The remainder of this paper is organised as follows. In Section~\ref{sec:simulations}, we describe the signal and background simulations, the event reconstruction procedure and the multivariate classification strategy. The resulting invariant mass distributions and expected statistical significances are then presented and discussed.
Finally, Section~\ref{sec:conclusions} summarises our findings and their implications for searches for additional NMSSM Higgs bosons at the HL-LHC.

\section{Simulations}
\label{sec:simulations}

The contributions of CP-even states to resonant di-Higgs production has already been demonstrated at the hadronisation level in previous study \cite{Moretti2025} (also see \cite{Moretti2023}). The present work serves as a follow-up, examining the final state consisting of two photons and two bottom quarks arising from the production of a resonant heavy Higgs boson within the context of the HL-LHC, including an analysis of kinematic distributions at the detector level. Such an approach has not been explored in the aforementioned preceding study. The success of this search depends on how well the signals can be distinguished from processes that leave similar traces in the detector: therefore, in our analysis, we first identify signal events and the corresponding background samples. Subsequently, we  discuss how these events are classified to enhance statistical significance.

\subsection{Signal and background selection}

When analysing actual detector data, one must account for irreducible and reducible backgrounds in addition to the intrinsic background. It is possible for the final states to manifest themselves as different states in the detector results, or conversely, different final states may be misidentified as the target state. Key factors contributing to this deviation include misidentification during jet tagging, variations in photon detection efficiency, and instances where genuine photons fail to meet isolation criteria, among others. In the background analysis for the $b\bar{b}\gamma\gamma$ final state, "photon + jets" and "diphoton + jets" processes are particularly relevant \cite{CMS-1, ATLAS2022, ATLAS2023}. Consequently, to construct a realistic background model, four distinct four particle final state background processes ($pp \to p_{1-4}$) have been incorporated into the study:
\begin{equation*}
 pp \to \gamma jjj, \quad pp \to \gamma \gamma jj, \quad pp \to b\bar{b}\gamma j, \quad pp \to b\bar{b}\gamma \gamma,   
\end{equation*}
\noindent whereas the signal is considered as $ p p \rightarrow S^0_1 \rightarrow hh $ before the SM Higgs decays. {\sc MadGraph 3.6.7} \cite{Madgraph} was used for Monte Carlo (MC) simulations, whereas {\sc Pythia 8} and {\sc Delphes} 3 modules were utilised for hadronisation and detector level simulations, respectively \cite{Pythia, Delphes2014}. Probability of a jet-to-photon misidentification is given by:
\begin{equation}
    \epsilon_{j \rightarrow \gamma } = 7.0 \times 10^{-4} \; e^{(- p_T / 187)} 
\end{equation}
\noindent consistent with the literature \cite{JetFakeProb1, JetFakeProb2}.

\begin{figure}[H]
    \centering
    \includegraphics[width=0.8\textwidth]{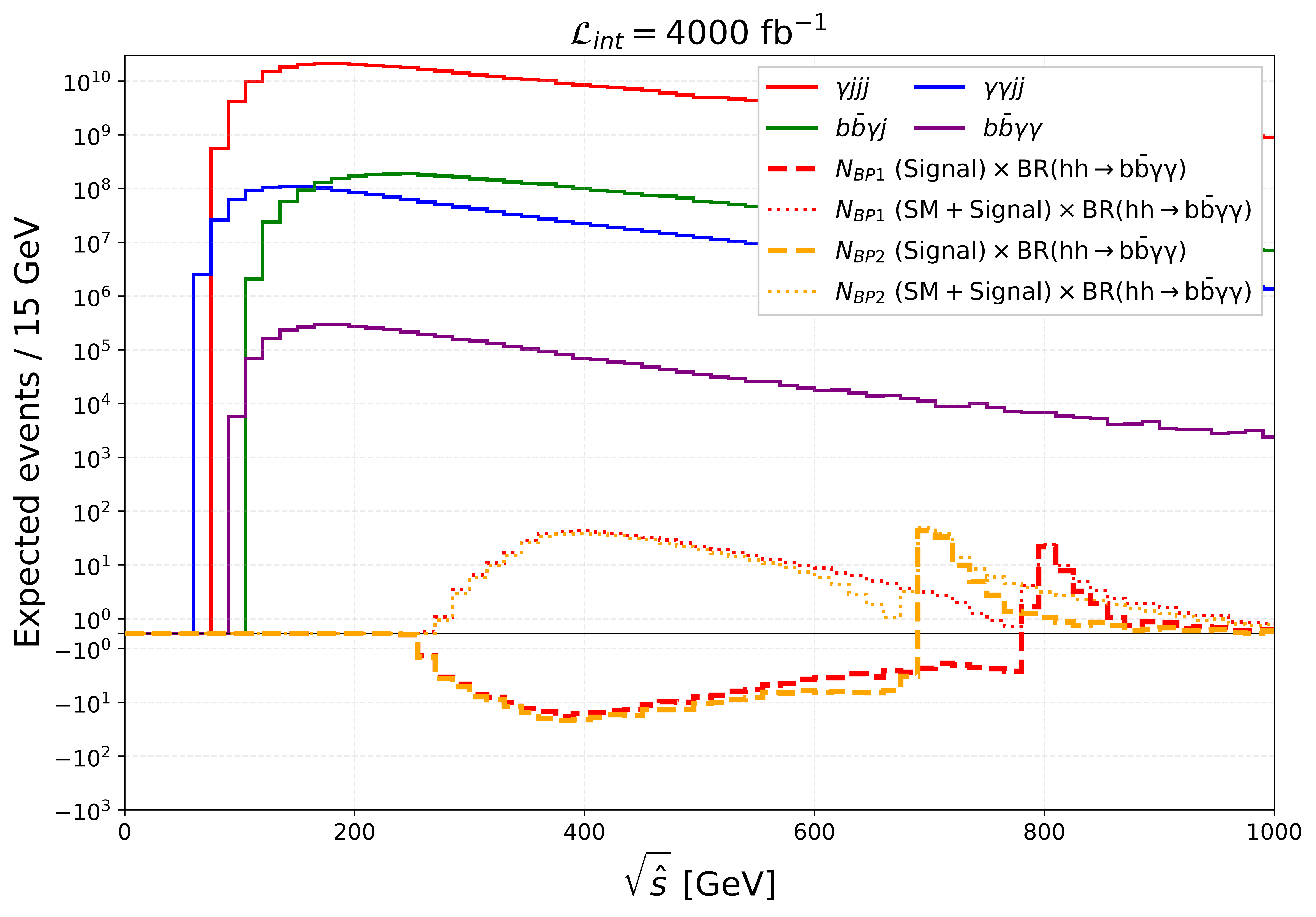}
    \caption{Histogram of expected number of events on HL-LHC at parton level with respect to di-Higgs invariant mass of the four non-resonant background and two NMSSM BPs. The dotted red (BP1, 800 GeV) and orange (BP2, 700 GeV) curves show the expected \(hh \to b\bar b\gamma\gamma\) yields, including the SM contribution, the new physics signal, and their interference. The solid curves show the four background channels separately. For each benchmark, the dashed curve of the same color is obtained by subtracting the SM \(hh\) yield bin by bin. This difference contains both the signal and its interference with the intrinsic SM amplitude. A negative bin therefore denotes a deficit relative to the physical SM prediction, rather than a negative nonphysical event count.}
    \label{fig:1}
\end{figure}

Figure 1 displays the expected total number of events for these four background processes at the HL-LHC (corresponding to the target integrated luminosity), plotted as a function of the partonic center-of-mass energy that corresponds to the invariant mass ($ \sqrt{\hat{s}} = M_{b\bar b\gamma\gamma}$) at the parton level (i.e., prior to parton showering). In the calculations performed, the HL-LHC luminosity values were incorporated, $\mathcal{L}_{\rm int} = 4000 fb^{-1}$, along with combined simulation results from the ATLAS and CMS experiments. Furthermore,  QCD-K factors for signal (and intrinsic) backgrounds as well as (ir)reducible ones  are assumed to be 2.0 \cite{Moretti2025, QCD_K_signal1, QCD_K_signal2} and 1.5 \cite{QCD_K_bg1, QCD_K_bg2, QCD_K_bg3, QCD_K_bg4}, respectively.

For the NMSSM BPs selected for the signals, two primary considerations were taken into account: firstly, whether the chosen NMSSM parameters or corresponding results had already been excluded (please see \cite{ATLAS2023}); secondly, whether all physical outcomes derived from the independent parameters which define these dependent parameters are indeed physically valid. The software packages {\sc SPheno 4.0.4} \cite{SPheno1, SPheno2} and {\sc NMSSMTools 6.2.2} \cite{NMSSMTools, NMSSMTools2} were used for this purpose. One of these NMSSM BPs has already been presented in a previous study (BP1 in the present study is BP4 in Ref. \cite{Moretti2025}). The NMSSM parameters for two such BPs are provided  in Table \ref{tab:signal-benchmarks}.
\begin{table}[!t]
  \centering
  \caption{Input parameters, and total width-over-mass ratios
    for the two signal BPs. The two heavy CP-even
    scalars, \(S_1^0\) and \(S_2^0\), are ordered by increasing mass. (As intimated, the role of $S^0_2$ is negligible phenomenologically.) Cross section values do not include the BR($hh\to b \bar b \gamma \gamma$) and the cross section $\sigma_{\rm tot}$ comprises all diagrams entering the $gg\to hh$ process. (The forthcoming differential distributions in Figure~\ref{fig:1} show the actual di-Higgs signals above the intrinsic background.)}
  \label{tab:signal-benchmarks}
  \setlength{\tabcolsep}{4pt}
  \begin{tabular}{@{}lrr@{}}
    \toprule
    \textbf{Parameter} & \textbf{BP1} & \textbf{BP2} \\
    \midrule
    \(\tan\beta\)                       & \(2.31\)                & \(2.41\) \\
    \(\lambda\)                        & \(0.650\)                & \(0.225\) \\
    \(\kappa\)                         & \(0.680\)                & \(0.680\) \\
    \(A_\lambda\) [GeV]                & \(-220\)                & \(-220\) \\
    \(A_\kappa\) [GeV]                 & \(-100\)                & \(-100\) \\
    \(\mu_{\mathrm{eff}}\) [GeV]       & \(590\)                 & \(528\) \\
    \midrule
    \(m_{S_1^0}\) [GeV]                & \(800\)                 & \(700\) \\
    \(m_{S_2^0}\) [GeV]                & \(1200\)                & \(1000\) \\
    \(m_{\tilde{t}_1}\) [GeV]          & \(600\)                 & \(600\) \\
    \(m_{\tilde{t}_2}\) [GeV]          & \(1400\)                & \(1400\) \\
    \(m_{\tilde{b}_1}\) [GeV]          & \(1400\)                & \(1400\) \\
    \(m_{\tilde{b}_2}\) [GeV]          & \(1600\)                & \(1600\) \\
    \midrule
    \((\Gamma/m)_{S_1^0}\)             & \(1.67 \times 10^{-2}\)  & \(1.51 \times 10^{-2}\) \\
    \((\Gamma/m)_{S_2^0}\)             & \(1.14 \times 10^{-2}\)  & \(1.19 \times 10^{-2}\) \\
    $\sigma_{\rm tot}$ (fb)           & 1.23  & 3.08 \\
    \bottomrule
  \end{tabular}
\end{table}

 It is necessary to reduce background data while preserving as much signal data as possible in order to achieve high statistical significance. However, direct information regarding the two photons and the $b$-quark pair can be lost during the parton showering process and subsequent detector simulation stages. A detector level cut selection is implemented and afterwards a Machine Learning (ML) model is trained to address this issue classifying signal and all background events. The next subsections are dedicated to event reconstruction with chosen cuts, classifier model and corresponding results.

\subsection{Event reconstruction}

The first stage of reconstruction of objects in the final state was perfrormed using the anti-$k_T$ algorithm \cite{anti_kT} with jet cone radius $\Delta R = 0.5$. In addition, the $h\to b\bar b$ candidates are reconstructed by testing all two and three jet combinations formed from jets with $|\eta|<2.5$ such that at least two jets must pass the $b$-tagging requirement, evaluated using the \texttt{Jet.BTag} features of Delphes. The selected combination is the one whose invariant mass is closest to $125~\mathrm{GeV}$ within the specified mass window of $M_{jj}$. A full set of cuts are given in Table \ref{tab:cms-selected-cuts-700gev}. If a three-jet combination is selected, the third jet may be untagged and its four-momentum is included in the jet-system mass. For each event, all pairs of photons satisfying $|\eta|<2.5$ are considered as well as  jets. Photon candidates were required to satisfy $I_{\rm rel} \leq 0.12$ where $I_{\rm rel}$ is the scalar sum of the transverse momenta of surrounding particle-flow objects within an isolation cone of $\Delta R = 0.30$, divided by the candidate's transverse momentum. These kinematic cuts and event selection criteria keeps  approximately $20\%$ of the parton level BP1 and BP2 signal events, respectively. True positive rate (correct reconstruction of $b\bar b \gamma \gamma$ events) is over $90\%$ for both signals.

\begin{table}[!t]
  \centering
  \small
  \caption{Selected detector-level cuts for the two NMSSM BPs and all backgrounds.}
  \label{tab:cms-selected-cuts-700gev}
  \begin{tabular}{@{}l@{\qquad}l@{}}
    \toprule
    \textbf{BP1:} $M_{S^0_1}=800~\mathrm{GeV}$ &
    \textbf{BP2:} $M_{S^0_1}=700~\mathrm{GeV}$ \\
    \specialrule{1pt}{4pt}{4pt}
    \multicolumn{2}{@{}l}{\textit{Reconstruction Preselection Cuts}} \\[2pt]
    \specialrule{1pt}{4pt}{4pt}
    $101~\mathrm{GeV} < M_{\gamma\gamma} < 146~\mathrm{GeV}$ &
    $101~\mathrm{GeV} < M_{\gamma\gamma} < 148~\mathrm{GeV}$ \\
    $90~\mathrm{GeV} < M_{jj} < 170~\mathrm{GeV}$ &
    $90~\mathrm{GeV} < M_{jj} < 170~\mathrm{GeV}$ \\
    $|\eta_j|,\,|\eta_\gamma| < 2.5$ &
    $|\eta_j|,\,|\eta_\gamma| < 2.5$ \\
    $625~\mathrm{GeV} < M_{\gamma\gamma jj} < 875~\mathrm{GeV}$ &
    $575~\mathrm{GeV} < M_{\gamma\gamma jj} < 825~\mathrm{GeV}$ \\
    \specialrule{1pt}{4pt}{4pt}
    \multicolumn{2}{@{}l}{\textit{Additional Detector Level Cuts}} \\[2pt]
    \specialrule{1pt}{4pt}{4pt}
    $|\Delta\eta_{\gamma\gamma}| \leq 3.23$ &
    $|\Delta\eta_{\gamma\gamma}| \leq 2.89$ \\
    $\Delta R_{\gamma\gamma} \leq 3.97$ &
    $\Delta R_{\gamma\gamma} \leq 3.84$ \\
    $S_{\mathrm{T}} \geq 225~\mathrm{GeV}$ &
    $S_{\mathrm{T}} \geq 185~\mathrm{GeV}$ \\
    $578~\mathrm{GeV} \leq M^\star \leq 896~\mathrm{GeV}$ &
    $536~\mathrm{GeV} \leq M^\star \leq 836~\mathrm{GeV}$ \\
    $E_{\gamma_2} > 70~\mathrm{GeV}$ &
    $E_{\gamma_2} > 70~\mathrm{GeV}$ \\
    $\Delta R_{hh} \leq 7.43$ &
    $\Delta R_{hh} \leq 7.84$ \\
    \bottomrule
  \end{tabular}
\end{table}

Hereafter,  $S_{\mathrm{T}}$ is the scalar sum of the transverse momenta of the selected jets and photons and $E_{\gamma_2}$ is the energy of the subleading photon. The corrected mass variable is defined as $M^\star=M_{b\bar b\gamma\gamma}-M_{bb}^{\mathrm{reco}} -M_{\gamma\gamma}+250~\mathrm{GeV}$, where $M_{bb}^{\mathrm{reco}}$ is the mass of the reconstructed hadronic Higgs candidate.

In the $S^0_1$ rest frame, each SM Higgs carries momentum, $p_h^{*} = \sqrt{M_{S^0_1}^{2} / 4 - m_h^{2}}$, approximately $380~\mathrm{GeV}$ for BP1 and $327~\mathrm{GeV}$ for BP2. For Higgs bosons produced with large transverse momentum, a nearly symmetric two-body decay has an approximate opening angle $\Delta R\simeq 2m_h/p_{\mathrm{T},h}$. The resulting collimation motivates the use of a large-radius jet with resolved substructure when the $b$ and $\bar b$ partons are difficult to reconstruct as two separate jets. The analogous collimation of the two photons motivates an upper bound on $\Delta R_{\gamma\gamma}$, while the lower bound on $S_{\mathrm{T}}$ selects events with a harder final state. The diphoton and hadronic mass cuts constrain the reconstructed Higgs candidates, while the variable $\Delta R_{hh}$ quantifies their angular separation in the $(\eta,\phi)$ plane. An upper bound on $\Delta R_{hh}$ therefore suppresses events in which the two Higgs candidates are widely separated.

\subsection{Signal and background classification}

An XGBoost based BDT classifier with supervised learning was implemented after the reconstruction phase. Two separate models for two BPs were trained by independent signal and background events. Model hyperparameters were tuned using Optuna to maximize the mean Receiver Operating Characteristic/Area Under the Curve (ROC/AUC) value obtained from fivefold cross validation, with class proportions preserved. The sweep encompassed the number and depth of trees, learning rate, row and feature sampling rates, regularisation parameters and class-specific weights used to compensate for class imbalance. Weights associated with physical events were utilised in the calculation of yield and significance, while class weights were employed during model training. For each mass hypothesis, the BDT score threshold was scanned from 0 to 1 within a tolerance of 0.01, using out of fold scores for validation events that passed the selection criteria. The resulting thresholds are 0.88 for BP1 and 0.90 for BP2. The unweighted ROC/AUC values, evaluated on MC test samples, were found to be over 0.97 for both BPs.

\begin{figure}[H]
    \centering
    \includegraphics[width=0.9\textwidth]{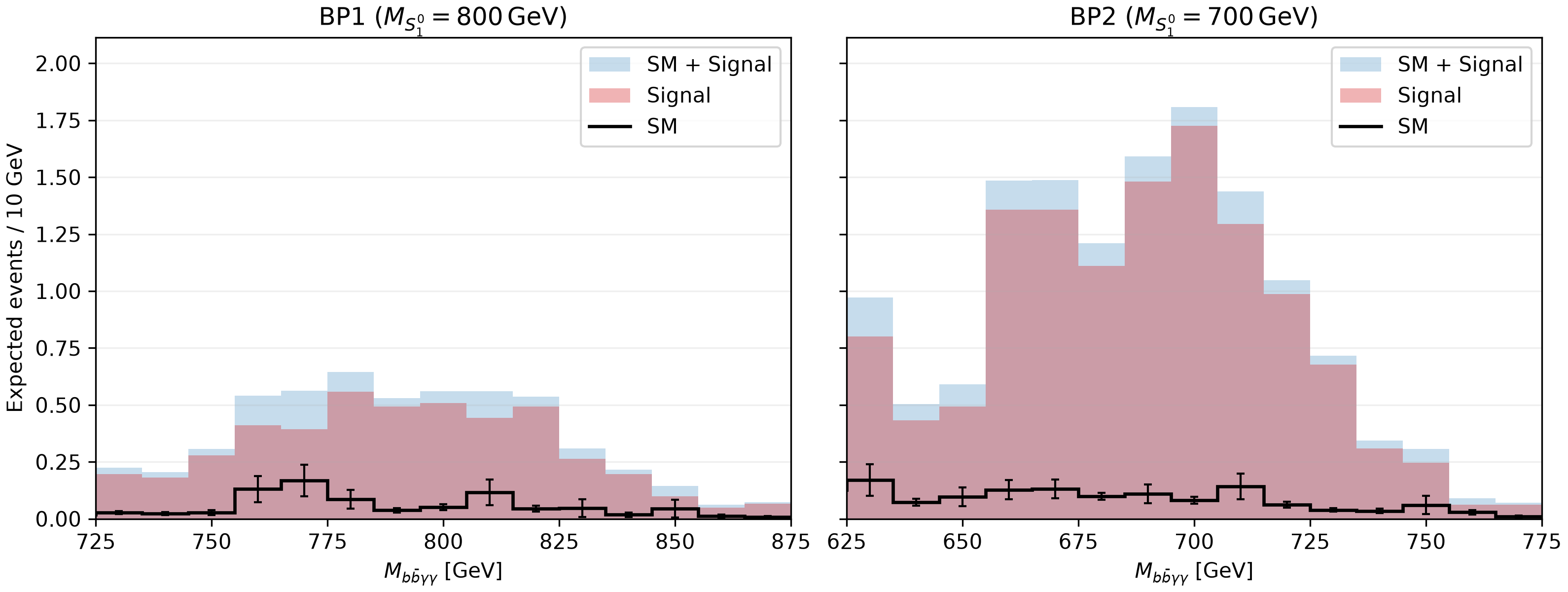}
    \caption{Expected $M_{b\bar{b}\gamma\gamma}$ distributions after the BDT selection for  BP1 (left panel) and BP2 (right panel).}
    \label{fig:2}
\end{figure}

Figure~2 shows the expected event yields as a function of the reconstructed di-Higgs invariant mass for the two BPs. The distributions are obtained from events simulated with the CMS detector response after reconstruction and selection of the diphoton and hadronic Higgs candidates, application of the kinematic cuts listed in Table~\ref{tab:cms-selected-cuts-700gev} and the BDT selection. The resulting Asimov significances are $Z_A = 3.39$ for BP1 ($800~\mathrm{GeV}$) and $Z_A = 6.14$ for BP2 ($700~\mathrm{GeV}$). Assuming comparable sensitivity for the ATLAS experiment, statistical independence between the two datasets and negligible correlated systematic uncertainties, a combined ATLAS and CMS analysis could potentially enhance the expected significances by a factor of $\sqrt{2}$, reaching $4.79$ and $8.68$ for BP1 and BP2, respectively. In this manner, a similar detector level simulations were performed for ATLAS scheme, as illustrated in Figure 3 using matched MC events processed with CMS configurations. The left panel shows the reconstructed $b\bar b\gamma\gamma$ invariant mass distribution for the sum of the four SM background processes while the right panel shows the corresponding distribution for, e.g.,  the archived BP2 signal sample ($M_{S^0_1}=700~\mathrm{GeV}$). Both panels show unweighted event counts after applying the same reconstruction categories available in both simulations and the same kinematic selection, before applying the BDT requirement. The background spectra have broadly similar shapes and both simulations reproduce the BP2 signal enhancement in the same mass region. This agreement supports the expectation of a comparable detector level response for ATLAS within the samples and categories studied here. However, a comparison of the final expected significances would require a specific evaluation of the residual backgrounds, which is beyond the scope of this work.

\begin{figure}[!t]
    \centering
    \includegraphics[width=0.9\textwidth]{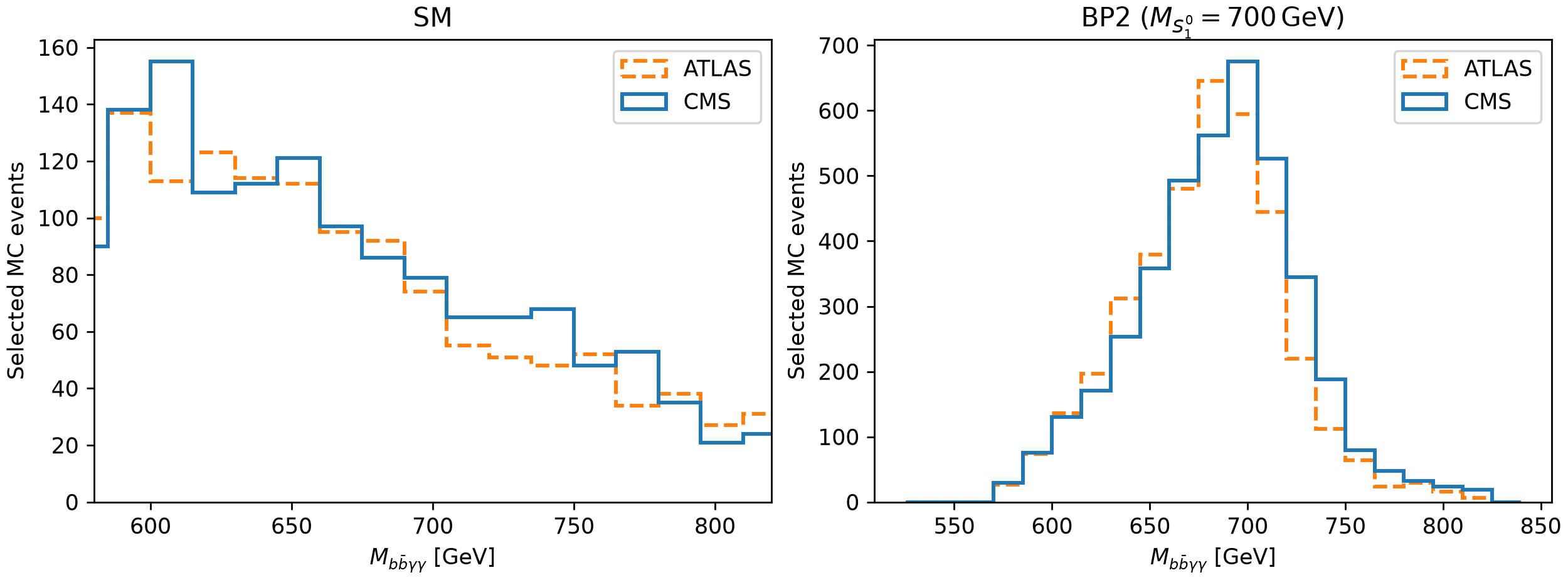}
    \caption{Reconstructed $b\bar b\gamma\gamma$ invariant mass distributions for the combined SM backgrounds (left) and the BP2 signal with $M_{S^0_1}=700~\mathrm{GeV}$ (right). The dashed (ATLAS) and solid (CMS) curves show unweighted counts of matched MC events simulated with the respective {\sc Delphes} configurations after the common reconstruction and kinematic selection, before the BDT requirement.}
\end{figure}

\section{Conclusions}
\label{sec:conclusions}

We have investigated the prospects for detecting resonant production of SM-like Higgs boson pairs in the NMSSM through the $b\bar b\gamma\gamma$ final state at the HL-LHC. The present analysis builds upon  previous investigation of the signal phenomenology of resonant di-Higgs production, which established the importance of additional neutral Higgs bosons, coloured scalar contributions and their interference effects in shaping the di-Higgs invariant mass spectrum. Here, we have extended that study by incorporating the dominant irreducible and reducible SM backgrounds and performing a dedicated detector-level signal-to-background analysis.

We have considered two representative NMSSM BPs featuring a heavy CP-even Higgs boson with a mass of 700 or 800 GeV, decaying into two SM-like Higgs bosons. Signal and background events have been generated using MC simulations, followed by parton showering, hadronisation and detector simulation. Dedicated reconstruction procedures and kinematic selections have been implemented to identify the $b\bar b$ and $ gamma\gamma$ Higgs candidates while suppressing the relevant SM backgrounds. The discrimination between signal and background has been further improved using a multivariate classification based on BDTs.

For an integrated luminosity of $4000~{\rm fb}^{-1}$, the analysis yields expected Asimov significances of $Z_A=6.14$ and $Z_A=3.39$ for the 700 and 800 GeV resonances, respectively, using a CMS-like detector simulation. These results indicate that the lighter resonance could be observable at the discovery level within the assumptions of the present analysis, whereas the heavier resonance could provide evidence for such 
an additional Higgs state.

We have also compared the reconstructed invariant mass distributions obtained using CMS-like and ATLAS-like detector simulations. The broadly similar distributions suggest that the two experiments may achieve comparable sensitivities for the BPs considered. Under the simplifying assumptions of statistically independent datasets, comparable individual sensitivities and negligible correlated systematic uncertainties, their combination could enhance the expected significances to approximately $8.68$ and $4.79$, respectively. A quantitative assessment of the combined reach would nevertheless require a dedicated treatment of the detector-dependent backgrounds and
systematic uncertainties.

Yet, our findings demonstrate that the $b\bar b\gamma\gamma$ channel offers promising sensitivity to resonant di-Higgs production in the NMSSM, despite its relatively small BR. In particular, the combination of efficient Higgs candidate reconstruction, suitable kinematic selections and multivariate ML classification through BDTs can substantially improve the separation of the resonant signal from both the instrinsic and (ir)reducible SM backgrounds.

Overall, this study represents a further step towards connecting the phenomenology of resonant di-Higgs production in extended supersymmetric Higgs sectors with experimentally accessible observables. By moving beyond the signal-level analysis of Ref.~\cite{Moretti2025} and explicitly addressing the separation of actual signal (including interference effects) from all SM backgrounds, we have demonstrated the potential of the HL-LHC to probe additional CP-even Higgs states through the $b\bar b\gamma\gamma$ signature, by exploiting mainstream ATLAS and CMS analyses.

\section*{Acknowledgments}
SM is supported in part through the NExT Institute and  STFC Consolidated Grant ST/C004240/1.

\bibliographystyle{apsrev4-1}
\bibliography{references}

\end{document}